\documentclass[conference]{IEEEtran}
\IEEEoverridecommandlockouts

\usepackage{cite}
\usepackage{amsmath,amssymb,amsfonts}
\usepackage{algorithmic}
\usepackage{graphicx}
\usepackage{textcomp}
\usepackage{xcolor}
\usepackage{multirow}
\usepackage{makecell}
\usepackage{jabbrv}
\def\BibTeX{{\rm B\kern-.05em{\sc i\kern-.025em b}\kern-.08em
    T\kern-.1667em\lower.7ex\hbox{E}\kern-.125emX}}

\begin{document}

\title{Spatio-Spectral Domain-Adversarial Learning for Cross-Session Semantic EEG Decoding

\thanks{This work was partly supported by the Institute of Information \& Communications Technology Planning \& Evaluation (IITP) grant funded by the Korea government (MSIT) (No. RS-2019-II190079, Artificial Intelligence Graduate School Program (Korea University)) and the National Research Foundation of Korea (NRF) grant funded by the Korea government (MSIT) (No. RS-2026-25608054, Development of Agentic Brain-To-Speech Technology Based on a Neural Foundation Model).}}

\author{
\IEEEauthorblockN{Byung-Kwan Ko}
\IEEEauthorblockA{\textit{Dept. of Artificial Intelligence} \\
\textit{Korea University}\\
Seoul, Republic of Korea \\
leaderbk525@korea.ac.kr} \\
\and

\IEEEauthorblockN{Jun-Young Kim}
\IEEEauthorblockA{\textit{Dept. of Artificial Intelligence} \\
\textit{Korea University} \\
Seoul, Republic of Korea \\
j\_y\_kim@korea.ac.kr}\\}

\maketitle

\begin{abstract}
Decoding semantic representation of speech directly from electroencephalogram (EEG) across multi-day sessions remains a critical challenge due to severe signal non-stationarity and session-dependent domain shifts. To achieve robust cross-session semantic decoding, we propose a framework that unifies spatio-spectral representations with domain-adversarial learning. By transforming raw EEG epochs into spatio-spectral manifolds, the encoder prioritizes robust spatial and frequency-band power dynamics—which encode distinct semantic categories—over session-vulnerable temporal micro-states, while the domain-adversarial network strips session-specific distribution discrepancies. Evaluated on cross-session semantic decoding across overt and whispered speech modalities, our framework achieved a balanced accuracy of 71.78~\% on overt and 61.08~\% on whispered semantic decoding without requiring any target-session recalibration. These findings demonstrate the potential of integrating spatio-spectral EEG representations with domain-adversarial learning to support robust cross-session semantic decoding without target-session recalibration, providing a promising foundation for practical EEG-based speech BCIs.
\end{abstract}

  
\section{INTRODUCTION}

Brain-computer interface (BCI) technology is rapidly evolving from conventional motor imagery and sensory-evoked paradigms toward intuitive, thought-based ``brain-to-speech" decoding~\cite{ahn2023multiscale, rahmani2026cross}. Unlike low-level acoustic or articulatory decoding, electroencephalogram (EEG)-based semantic decoding extracts conceptual representations directly from neural dynamics~\cite{radman2026grasp, rybavr2022neural}. This semantic approach offers a pivotal advantage because direct discrete classification across open-vocabulary lexicons remains intractable in EEG~\cite{defossez2023decoding, jeong2022competition}. Semantic decoding resolves this bottleneck by mapping neural signals into a structured semantic space, wherein fundamental categorical axes—most notably the distinction between abstract and concrete words—hierarchically constrain the massive word search space~\cite{tang2023semantic, huth2016natural}. Consequently, establishing robust binary semantic discrimination serves not merely as a benchmark task, but as a vital proof-of-concept demonstrating that high-dimensional semantic spaces can be reliably recovered from speech EEG prior to deploying continuous down stream tasks~\cite{kamble2022deep, de2024imagined}.

From a signal processing and machine learning perspective, extracting semantic representations from speech-related EEG poses formidable challenges compared to conventional BCI paradigms. Because conceptual language processing evokes subtle and widely distributed neural dynamics across the cortex, spatial filtering or hand-crafted temporal features are insufficient to capture these multi-scale interactions~\cite{yu2019weighted, zhao2020diagnosis}. More critically, evaluating speech EEG decoding models across multiple recording sessions highlights a fundamental bottleneck: severe cross-session non-stationarity~\cite{guo2025improving, lee2021decoding}. Daily fluctuations in scalp-electrode impedance, subtle sensor montaging offsets, and evolving physiological states introduce pronounced domain shifts between recording days. Overcoming this cross-session bottleneck requires a novel decoding architecture capable of jointly capturing dynamic time-frequency representations while explicitly suppressing inter-session domain variations~\cite{panwar2020modeling}. 

\begin{figure*}[t]
\centering
    \includegraphics[width=\textwidth]{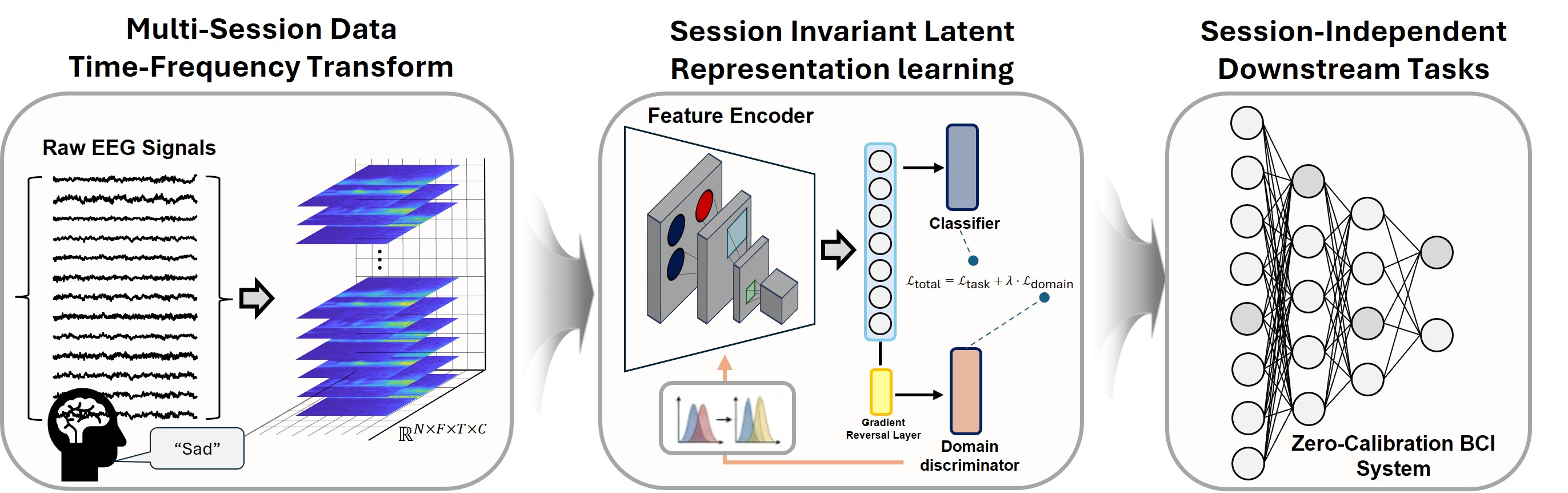}
    \caption{Overall framework pipeline comprising the multi-session data transform, session-invariant latent representation learning, and session-independent downstream tasks.}
    \label{figure1}    
    \vspace{-0.3cm}
\end{figure*}

To address these challenges, we propose a semantic decoding framework that integrates short-time Fourier transform (STFT) time-frequency representations with domain adversarial neural networks~\cite{lee2022hierspeech, choi2023diffhiervc}. First, to capture the dynamic time-frequency signatures of semantic processing, raw EEG signals are transformed into multi-scale STFT representations, preserving fine-grained spectral power variations across time windows. Second, to overcome cross-session domain shifts, a gradient reversal layer (GRL) is adopted to adversarially align feature distributions across different recording sessions~\cite{hang2019cross, kim2021fregan}. By penalizing session-discriminative features, the model forces the feature encoder to suppress session-specific noise and baseline shifts, thereby isolating domain-invariant semantic representations~\cite{shen2022contrastive}. By unifying multi-scale spectral feature extraction with session-adversarial learning method, this integrated approach achieves generalizable semantic decoding across sessions, laying a reliable preliminary foundation for non-invasive cross session brain-to-speech semantic decoding systems~\cite{lee2006gesture}.

\begin{table}[t]
\centering
\caption{Overview of Dataset Structure across Five Categories and Two Superordinate Classes.}
\label{table1}
\renewcommand{\arraystretch}{1.25}
\setlength{\tabcolsep}{4pt}
\begin{tabular*}{\columnwidth}{@{\extracolsep{\fill}} l l p{3.8cm} @{}}
\hline
\textbf{Superordinate Class} & \textbf{Category} & \textbf{Target Words} \\
\hline
\multirow{2}{*}{\textbf{Abstract}} & Emotion & Sad, Amused, Positive, Disappointed \\
 & Abstract Noun & Death, Weather, January, Conversation \\
\hline
\multirow{3}{*}{\textbf{Concrete}} & Fruit & Peach, Mango, Strawberry, Watermelon \\
 & Animal & Horse, Tiger, Buffalo, Alligator \\
 & Artifacts & House, Notebook, Apartment, Television \\
\hline
\textbf{2 Classes} & \textbf{5 Categories} & \textbf{20 Words} \\
\hline
\end{tabular*}
\end{table}

\section{METHODS}

\subsection{Data Description and Preprocessing}
In this study, we evaluated our framework using a structured 
speech EEG dataset collected from ten healthy participants 
across hierarchical semantic categories~\cite{lee2025eeg}. 
As summarized in Table~\ref{table1}, the dataset comprises 
20 target words evenly distributed across five distinct 
semantic categories—artifacts, emotions, fruits, abstract 
nouns, and animals (four words per category)—encompassing 
both abstract and concrete conceptual domains. EEG signals 
were recorded across three independent sessions conducted 
on separate days for each participant. Within each session, 
target words were presented under overt and whispered 
speech conditions, yielding 40 trials per word in sessions 
1 and 2 (20 repetitions per speech modality), and 120 trials 
per word in session 3 (60 repetitions per speech modality). 
For cross-session evaluation, data from sessions 1 and 3 
were pooled to form the training set, while session 2 was 
strictly held out as an unobserved target domain to assess 
cross-session generalization capability. Continuous EEG 
signals were acquired at a sampling rate of 1,000 Hz using 
a 128-channel EEG system (Brain Products GmbH, Germany), 
with FCz as the online reference electrode and FPz as the 
ground electrode. Ten concurrently recorded EMG channels 
were excluded from the decoding inputs, and only EEG 
channels were used for classification.

% In this study, we evaluated our framework using a structured speech EEG dataset collected from ten healthy participants across hierarchical semantic categories~\cite{lee2025eeg}. As summarized in Table \ref{table1}, the dataset comprises 20 target words evenly distributed across five distinct semantic categories—artifacts, emotions, fruits, abstract nouns, and animals (four subclasses per category)—providing a balanced representation across abstract and concrete conceptual domains. EEG signals were recorded across three independent sessions conducted on separate days for each participant. Within each session, target words were presented under overt and whispered conditions, yielding 40 trials per word in session 1 and 2 (20 repetitions per speech modality), and 120 trials per word in session 3 (60 repetitions per speech modality). For cross-session evaluation, data from sessions 1 and 3 were pooled to form the training set, while session 2 was strictly held out as an unobserved target domain to assess the cross-session generalization capability. Continuous 128-channel EEG data were acquired at a sampling rate of 1,000 Hz using a Brain Vision Recorder (Brain Products GmbH, Germany), with FCz as the online reference electrode and FPz as the ground electrode.

Continuous EEG signals were filtered using a 5th-order zero-phase Butterworth bandpass filter (0.5--125 Hz) and a 60 Hz notch filter  to eliminate baseline drift and powerline noise. Participants were instructed to initiate speech upon presentation of the visual speech cue. Epochs were segmented from -200 to 1500 ms relative to trial cue onset rather than actual articulation onset, with invalid retry blocks removed. Each epoch was baseline-corrected using the pre-cue interval (-200 to 0 ms) and cropped to the 0--1500 ms window (1,500 time points at 1,000 Hz).

%Continuous 128-channel EEG signals were filtered using a 5th-order zero-phase Butterworth bandpass filter (0.5–125 Hz) and a 60 Hz notch filter to eliminate baseline drift and powerline noise. The filtered data were segmented into epochs spanning -200 to 1500 ms relative to trial onset, with invalid retry blocks removed. Each epoch was baseline-corrected using the average amplitude of the pre-stimulus interval (-200 to 0 ms) and subsequently cropped to the 0–1500 ms post-stimulus window (1,500 time points at 1,000 Hz).
\subsection{Proposed Architecture}
To achieve session-invariant semantic decoding without data leakage, EEG signals recorded across three distinct days were evaluated using a held-out target session paradigm, where Sessions 1 and 3 served as the source domain $\mathcal{D}_S$ and Session 2 was reserved strictly as the unseen target domain $\mathcal{D}_T$ for abstract and concrete classification. Preprocessed EEG epochs ($-200\text{ to }1500\text{ ms}$) were transformed via STFT within $4\text{--}120\text{ Hz}$, producing $F = 29$ frequency bins and $T = 25$ time frames per channel; after log-magnitude scaling, global Z-score normalization was applied using source statistics ($\mu_S, \sigma_S$) to construct the input $\mathbf{X}_i \in \mathbb{R}^{29 \times 25 \times 127}$. This spatio-spectral feature representation is processed by a deep feature encoder to extract a 64-dimensional shared latent feature vector $\mathbf{z}_i \in \mathbb{R}^{64}$, which is simultaneously fed into a semantic classifier and an adversarial domain discriminator connected via a GRL~\cite{simanova2010identifying, lee2023voicereconstruction}. During end-to-end source training, the GRL reverses discriminator gradients during backpropagation to strip session-specific stylistic noise and force the encoder to construct session-invariant latent representations, while the network minimizes the joint objective function $\mathcal{L}_{\text{total}} = \mathcal{L}_{\text{semantic}}(\hat{y}, y) + \lambda \mathcal{L}_{\text{domain}}(\hat{d}, d)$. During cross-session inference on Session 2, only the trained feature encoder $G_f$ and task classifier $G_y$ are used, while the domain discriminator $G_d$ is employed exclusively for adversarial training on the source sessions.

\begin{table}[t]
\centering
\caption{Subject-Wise Cross-Session Semantic Decoding Performance (BACC) and Overall Mean ± Standard Deviation (SD) on Unseen Target Sessions.}
\label{table2}
\renewcommand{\arraystretch}{1.15}
\setlength{\tabcolsep}{3pt}
\begin{tabular*}{\columnwidth}{@{\extracolsep{\fill}} l c c c @{}}
\hline
\textbf{Subject} & \textbf{Overt} & \textbf{Whispered}\\
\hline
S01 & 0.7937 & 0.6198 \\
S02 & 0.6958 & 0.6167 \\
S03 & 0.6406 & 0.5573 \\
S04 & 0.6604 & 0.5448 \\
S05 & 0.7531 & 0.5583 \\
S06 & 0.8500 & 0.6979 \\
S07 & 0.7271 & 0.6542 \\
S08 & 0.8031 & 0.7012 \\
S09 & 0.5698 & 0.5002 \\
S10 & 0.6844 & 0.6594 \\
\hline
\textbf{Mean ± SD} & \textbf{0.7178 ± 0.084} & \textbf{0.6108 ± 0.068} \\
\hline
\end{tabular*}
\end{table}

\section{RESULTS AND DISCUSSION}

\subsection{Cross-Session Semantic Decoding Performance}
To evaluate the cross-session generalization capability of the proposed framework for session-independent downstream tasks, we conducted semantic classification on an unseen target domain (Session 2) across 10 subjects. Table~\ref{table2} summarizes the subject-wise balanced accuracy (BACC) for both overt and whispered speech modalities. The proposed framework achieved an overall mean BACC of 71.78~\% on overt speech and of 61.08~\% on whispered speech across all subjects, substantially exceeding the chance level of 50.0~\%. Individual semantic decoding accuracies remained consistently high across participants on overt speech, ranging from 56.98~\% (S09) to 85.00~\% (S06), demonstrating strong resilience against inter-session variability. Despite the attenuated signal-to-noise ratio inherent in whispered speech, the proposed architecture still maintained robust cross-session decoding accuracy without requiring any target-session recalibration data. 

\subsection{Impact of STFT Spatio-Spectral Representation}
To evaluate the comparative performance of the proposed framework, we compared it with ShallowConvNet~\cite{schirrmeister2017deep} and EEG Conformer~\cite{9991178} operating on raw temporal EEG signals under the same domain-adversarial learning strategy, as summarized in Table~\ref{table3}. These baseline models achieved lower mean BACCs of 55.69~\% and 62.01~\% on overt and of 50.51~\% and 53.14~\% on whispered speech, respectively.

\begin{table}[t]
\centering
\caption{Cross-session semantic decoding performance (BACC) of raw EEG baselines versus the proposed method on the unseen target sessions (mean ± standard deviation).}
\label{table3}
\renewcommand{\arraystretch}{1.15}
\setlength{\tabcolsep}{3pt}
\begin{tabular*}{\columnwidth}{@{\extracolsep{\fill}} l c c c @{}}
\hline
\textbf{Model} & \textbf{Overt} & \textbf{Whispered}\\
\hline
ShallowConvNet~\cite{schirrmeister2017deep} & 0.5569 ± 0.074 & 0.5051 ± 0.086\\
EEG Conformer~\cite{9991178}  & 0.6201 ± 0.080 & 0.5314 ± 0.095\\
\hline
Proposed  & 0.7178 ± 0.084 & 0.6108 ± 0.068\\
\hline
\end{tabular*}
\end{table}

The lower performance of raw temporal baselines may be partly attributed to the sensitivity of fine-grained temporal patterns to multi-day phase shifts, subtle electrode displacement, and non-stationary session noise~\cite{pei2011spatiotemporal}. From a semantic decoding perspective, distributed spatio-spectral power modulations, including regional $\alpha/\beta/\gamma$ band dynamics across fronto-temporal networks, provide relevant information for word processing~\cite{timothee2022imagined, martin2014decoding}. STFT transforms raw EEG epochs into structured spatio-spectral representations that may capture these spectral variations over time~\cite{bowers2019power}, potentially mitigating sensitivity to temporal non-stationarity~\cite{choi2024dddmvc}. Under a common domain-adversarial learning objective, the proposed framework achieved improved cross-session generalization compared with raw EEG baselines. However, since the models differ in both input representation and encoder architecture, the observed improvements cannot be attributed exclusively to STFT.

\begin{figure}[ht]
    \centering
    \includegraphics[width=1.0\columnwidth]{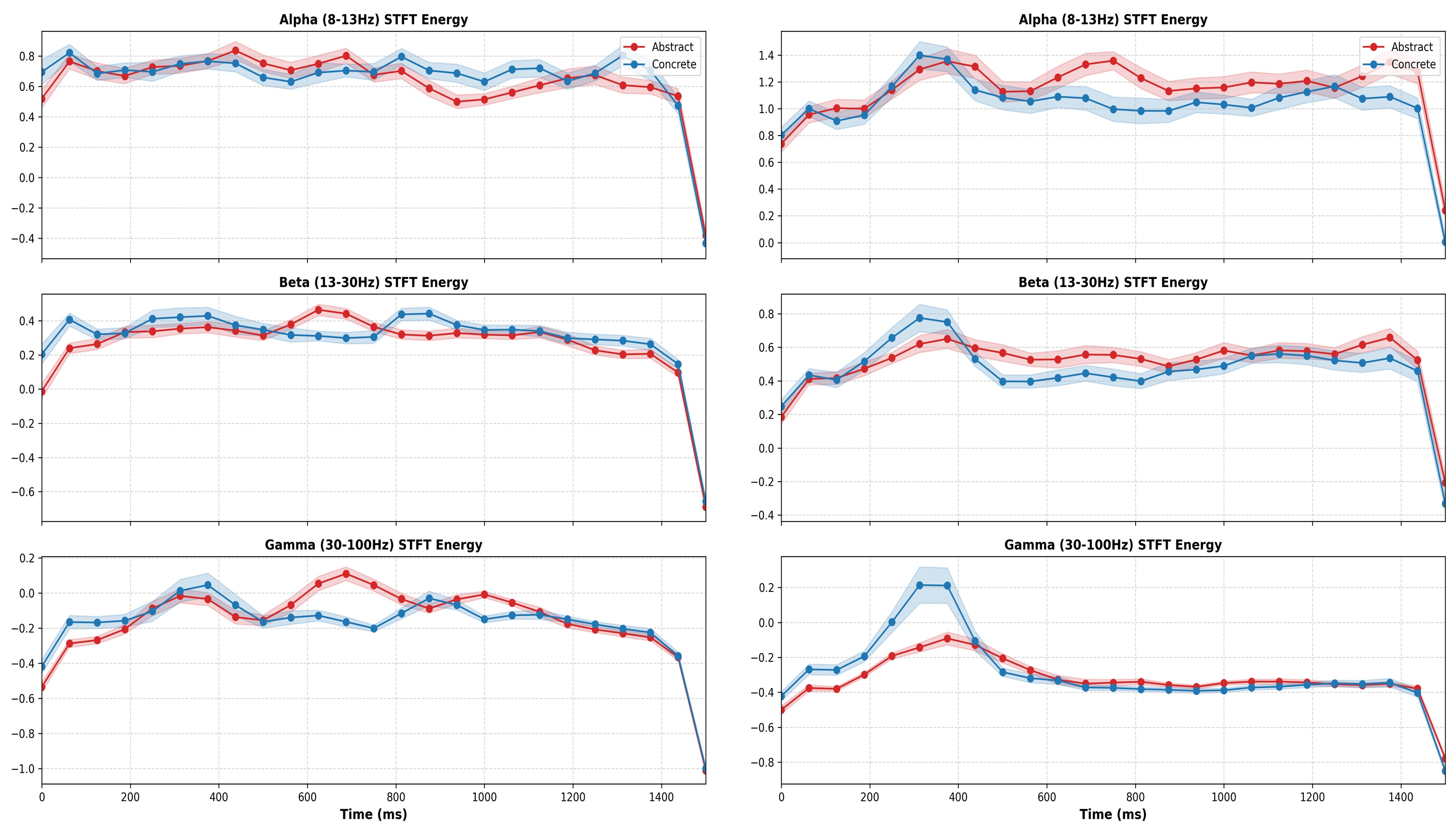}
    \caption{Spatio-spectral dynamics during cross-session semantic decoding. STFT energy maps of correctly inferred target-session trials for Subject 6 (left) and Subject 8 (right) across $\alpha$, $\beta$, and $\gamma$ bands (top to bottom). Red and blue lines denote abstract and concrete words, respectively.}
    \label{figure2}
    \vspace{-0.3cm} 
\end{figure}

\subsection{Exploratory Analysis of Spatio-Spectral Dynamics}
Time-frequency energy maps derived from correctly classified
target-session trials of two participants are shown in Fig.~\ref{figure2} as an exploratory
visualization of category-associated spectral patterns.
Abstract words exhibited higher sustained STFT energy
than concrete words between 400 and 1000 ms, whereas concrete words exhibited a transient high-frequency (30--120 Hz) energy increase
around 400 ms. Previous ERP studies have demonstrated
distinct neural processing patterns for abstract and concrete
words~\cite{kounios1994concreteness,barber2013concreteness},
including sustained responses and concreteness-related
spatiotemporal representations emerging around
450 ms~\cite{montefinese2025fine}.
While these findings provide a neurophysiological context
for the observed spectral differences, STFT energy alone
cannot establish specific ERP components, and contributions
from speech-related muscle activity cannot be
excluded~\cite{kim2015abstract}.

\section{CONCLUSION}
In this study, we presented a session-independent framework unifying spatio-spectral STFT representations with domain-adversarial learning for cross-session semantic EEG decoding. By mapping raw temporal EEG signals into structured spatio-spectral manifolds, the network effectively prioritizes invariant spatial and frequency-band power dynamics over session-vulnerable temporal micro-states, providing a robust substrate for session adaptation~\cite{lee2025hierspeechpp}. Experimental evaluations across both overt and whispered speech modalities demonstrated that the proposed model achieves robust cross-session decoding performance without requiring any target-session recalibration. 
Furthermore, time-frequency analyses revealed category-
associated spectral differences, providing an exploratory
perspective on abstract and concrete word processing.
However, the present findings are limited to overt and
whispered speech within the tested vocabulary, and the
potential contribution of articulatory activity cannot be
excluded. Future studies should investigate whether the
proposed framework generalizes to imagined speech while
carefully monitoring residual muscle activity.
Overall, this work provides a foundation for developing
session-independent EEG-based speech decoding systems

\bibliographystyle{jabbrv_IEEEtran}
\bibliography{references}

\end{document}